\documentclass[a4paper,11pt]{article}
\pdfoutput=1 
\usepackage{jcappub}
\usepackage[T1]{fontenc} 
\makeatletter
\def\@fpheader{\relax}
\makeatother
\usepackage{amsmath,amsfonts}
\usepackage{array}
\usepackage{caption}
\usepackage{geometry}
\usepackage{colortbl} 
\usepackage[dvipsnames]{xcolor}

\usepackage{multirow}
\usepackage{placeins} 

\usepackage{graphicx}      
\usepackage{subcaption} 

\usepackage{verbatim} 
\usepackage{soul} 

\title{Gamma-Ray Line Constraints on Vector Dark Matter with Fermi-LAT, H.E.S.S., and CTAO}

\author[a,b]{Letícia Guedes,}
\author[a,c]{Vítor Pereira,}
\author[a,c,d,e]{Farinaldo S. Queiroz,}
\author[a,e,f]{Amanda Rodríguez}

\affiliation[a]{International Institute of Physics, Federal University of Rio Grande do Norte, Campus Universit\'ario, Lagoa Nova, Natal-RN 59078-970, Brazil} 
\affiliation[b]{Institute for Particle Physics and Astrophysics, ETH Zurich,
Otto-Stern-Weg 5, 8093 Z\"urich, Switzerland}
\affiliation[c]{Max-Planck-Institut f\"{u}r Kernphysik, Saupfercheckweg 1, 69117 Heidelberg, Germany}
\affiliation[d]{Millennium Institute for Subatomic Physics at the High-Energy Frontier (SAPHIR) of ANID, Fern\'andez Concha 700, Santiago, Chile}
\affiliation[e]{Departamento de F\'isica, Universidad T\'ecnica Federico Santa Mar\'ia, Casilla 110-V, Valpara\'iso, Chile }
\affiliation[f]{ Instituto de F\'isica, Pontificia Universidad Cat\'olica de Valpara\'iso, Avenida Universidad 330, Curauma, Valpara\'iso, Chile}

\emailAdd{leticia.guedes.110@ufrn.edu.br}
\emailAdd{vitor.pereira.128@ufrn.edu.br, vitor.pereira@mpi-hd.mpg.de}
\emailAdd{amanda.rodriguez@usm.cl}
\emailAdd{farinaldo.queiroz@ufrn.br}

\abstract{Using the projected sensitivity of the CTAO for $500~\mathrm{h}$ of exposure, 14 years of Fermi-LAT data, and $546~\mathrm{h}$ of H.E.S.S. observations, all targeting the Galactic Center, we derive projected and current limits on the production of gamma-ray lines stemming from a vector dark matter model. Using an effective field theory description, we compute the annihilation cross section in terms of the dark matter mass and effective energy scale, and compare it with the current and projected limits from these gamma-ray instruments to derive lower bounds on $\Lambda$. In the $300$~GeV to $2$~TeV mass range, the instruments provide overlapping constraints, with CTAO expected to outperform H.E.S.S. at higher dark matter masses. In particular, CTAO is projected to probe effective energy scales up to $\Lambda\simeq2.2~\mathrm{TeV}$ at $m_{\chi_1}=1~\mathrm{TeV}$ for $m_{\chi_2}/m_{\chi_1}=1.1$ and an Einasto halo profile. Finally, we investigate the complementarity with the expected LHC and HL-LHC sensitivities within the same model, highlighting CTAO as a promising instrument for future searches for vector dark matter.}


\begin{document} 

\maketitle
\flushbottom

\section{Introduction}\label{sec:intro}

The concept of Dark Matter (DM) has emerged from observational evidence indicating a mass excess in the universe that exerts gravitational effects but is not detectable through electromagnetic interactions \cite{Rubin:1970zza,Zwicky:1933gu,Clowe_2006}. These observations suggest that DM accounts for roughly 85\% of the total matter content of the universe \cite{Planck:2018vyg}. Hence, it is approximately five times more abundant than baryonic matter. However, the nature of DM and its interaction with Standard Model (SM) particles are unknown.

Several detection strategies have been proposed to address this puzzle \cite{Lewin:1995rx,Peter:2012rz,Freese:2012xd,MarrodanUndagoitia:2015veg,Aramaki:2015pii,Gaskins:2016cha,Kahlhoefer:2017dnp,Boveia_2018}. In this work, we focus on indirect detection, which refers to detecting the byproducts of DM annihilation or decay. Annihilation into SM particles can produce prompt gamma rays and secondary photons from unstable final states. Even DM annihilations into neutrino lines give rise to gamma-rays when electroweak corrections are accounted for \cite{Queiroz:2016zwd}. Hence, gamma-rays are natural candidates for DM searches. Moreover, gamma rays travel without deflection to the observer, preserving the prompt gamma-ray spectrum and allowing source mapping. This information helps distinguish signal from background sources and characterize the DM signal. 

Gamma-ray production from DM annihilation can occur through two distinct channels, which in turn generate two characteristic signal types: a continuous signal and a monochromatic line signal \cite{HESS:2018cbt}. In the first case, a continuum signal arises from the direct annihilation of DM particles into SM particles, which subsequently decay or hadronize, producing a gamma-ray spectrum spanning a wide energy range. Recent EFT studies have also constrained lepton-flavor-violating interactions of scalar, fermionic, and vector DM using continuum photon spectra and cosmic-ray positron data~\cite{Jahedi2026LFV}. On the other hand, monochromatic line signals typically result from loop-level annihilation processes into a photon and another neutral particle $Y=\gamma,Z,h$. The photon energy in this process is given by $E_{\gamma}=m_{DM}\left(1-m^2_{Y}/4m^2_{DM}\right)$. In the particular case of $Y=\gamma$, the gamma energy matches the DM mass. The absence of known gamma-ray lines from astrophysical sources makes its observation a strong signature of DM \cite{HESS:2011zpk,Bringmann:2012ez,Cirelli:2010xx,Fermi-LAT:2013thd}.

One of the most promising target regions to search for this type of DM signatures is the Galactic Center (GC), due to its high expected DM density and proximity to Earth. Under this premise, the Fermi Large Area Telescope (Fermi-LAT) has collected more than a decade of observational data in the GC region \cite{Fermi-LAT:2015sau}. A key improvement over previous work is the use of reprocessed data with event selection (PASS-8) \cite{Fermi-LAT:2015kyq,Fermi-LAT:2013thd}, with 14 years of gamma-ray data in the energy range 10 GeV to 2 TeV \cite{Foster:2022nva}. However, no significant excess was found, leading to upper limits on the DM annihilation cross section into gamma-ray lines. Similarly, the High Energy Stereoscopic System (H.E.S.S.) collaboration recently searched for gamma-ray line signals toward the GC region. The analysis uses 546 hours of observations collected between 2014 and 2020 as part of the Inner Galaxy Survey (IGS). Again, no significant gamma-ray line signal was observed, allowing the collaboration to constrain the DM annihilation cross section into gamma-ray lines for DM masses ranging from 300 GeV to 70 TeV~\cite{HESS:2026ila}.

The Cherenkov Telescope Array Observatory (CTAO) will significantly improve the sensitivity to gamma-ray signals in the $60$~GeV and $100$~TeV energy range and probe annihilation cross-sections natural for thermal relics \cite{Arcadi:2017kky,Arcadi:2024ukq}. Considering a total exposure of 500 h to the Galactic Center, CTAO estimated its sensitivity to gamma-ray line signals from DM annihilation in the 200 GeV and 100 TeV energy range \cite{CTAO:2024wvb}. Considering an Einasto DM density profile for the DM distribution and the expected astrophysical sources, CTAO is projected to improve upon the sensitivity of current gamma-ray observatories, particularly in the multi-TeV mass range.


That said, we use the current limits from Fermi-LAT and H.E.S.S. telescopes and the projected reach of the CTAO to constrain gamma-ray line emission from a vector DM model \cite{Aebischer:2022wnl}. We describe the interactions using an effective field theory. In this description, two insertions of the effective vertices generate the $\gamma\gamma$ and $\gamma Z$ channels at tree level through $t$- and $u$-channel $\chi_2$ exchange. First, we introduce gamma-ray signals. Secondly, we present the model and compute the annihilation into gamma-ray lines. Later, we compare the findings with existing and projected limits and derive bounds on the effective interaction energy scale,  and investigate the complementarity between indirect gamma-ray searches and collider constraints from the LHC and HL-LHC before drawing our conclusions. 

\section{Dark Matter Signal}\label{sec:DMsignal}

The gamma-ray flux resulting from DM annihilation depends on spectral and spatial signatures provided by the gamma-ray production mechanism and the DM distribution in the target source, respectively. The differential flux for self-conjugate DM is given by the equation~\cite{Gaskins:2016cha}, 
\begin{equation}
        \frac{d\Phi}{d\Omega dE} = \frac{\langle \sigma v \rangle}{8\pi m_{\chi}^2} \frac{dN}{dE} J(\Omega) \ ,
\label{eqDMflux}
\end{equation}
where $\langle \sigma v \rangle$ is the velocity-averaged annihilation cross-section (hereafter referred to simply as the annihilation cross section), $dN/dE$ is the energy spectrum, and $J(\Omega)$ is the directional astrophysical factor that accounts for the DM density distribution ($\rho(r)$) in the target along the line of sight, 
\begin{equation}
    J(\Omega) = \int_{\mathrm{l.o.s.}} \rho^2 \left(\vec{r}(s,\Omega)\right) ds \ ,
\label{eq:j}
\end{equation}

The gamma-ray spectrum is found to be,
\begin{equation}
    \left(\frac{dN_\gamma}{dE}\right) = 2\,\delta\!\left(E-E_{\gamma\gamma}\right)
\label{eq:dn1}
\end{equation}
where $E_{\gamma\gamma}=m_{\chi_1}$ and the factor of two counts the two photons per annihilation. For $\gamma Z$, the photon yield is $\delta(E-E_{\gamma Z})$. Throughout, we assume that $\chi_1$ accounts for all of the halo dark matter.
    
For a region of interest (ROI), the integrated astrophysical factor is $J_{\mathrm{ROI}}=\int_{\mathrm{ROI}}d\Omega\,J(\Omega)$. As no excess of events was observed, a limit on the gamma-ray flux resulting from DM annihilation is found. This flux will now depend on particle physics quantities, namely the velocity-averaged annihilation cross-section and the energy spectrum. The final-state annihilation and the DM mass determine the energy spectrum. Thus, one now needs to find the normalization of the energy flux, which is governed by the annihilation cross-section that satisfies the upper limit on the gamma-ray flux. In simple terms, this is the reasoning behind the limits derived by Fermi-LAT and H.E.S.S. collaborations. With that in mind, we will present a vector DM model and compute the annihilation cross section.

\FloatBarrier
\section{Vector Dark Matter}\label{VDM}

\subsection{Model}
Several DM models have been put forth; see \cite{Arcadi:2017kky,Arcadi:2024ukq} for recent reviews. The vector DM framework remains comparatively less explored~\cite{Graham:2015rva,Hambye:2008bq,Bastero-Gil:2018uel,Ahmed:2020fhc}, but it has gained attention recently \cite{Escalona:2024zkb,Ai:2024ikj,YaserAyazi:2024hpj,Das:2024tfe,Tran:2025msj,Banerjee:2025ejz,Foguel:2025hio,Lysenko:2025sdo,Benincasa:2025tdr,Das:2025uoa,Khan:2025keb,Marriott-Best:2025sez,Liang:2025kkl}. A well-studied scenario involving new vector fields is the dark photon model \cite{Holdom:1985ag,Fayet:1990wx,Pospelov:2007mp,Fayet:2007ua}, which is governed by the gauge-invariant Lagrangian $\mathcal{L}_{mix} \supset \epsilon B_{\mu\nu}\, \chi^{ \mu\nu}$, where $\epsilon$ is the kinetic mixing, $B_{\mu\nu}=\partial_\mu B_\nu-\partial_\nu B_\mu$, $\chi_{\mu\nu}=\partial_\mu\chi_\nu-\partial_\nu\chi_\mu$, $\chi$ is the dark photon, and $B_\mu=\cos\theta_W A_\mu-\sin\theta_W Z_\mu$.

In this work, we consider a vector DM scenario that differs from the conventional kinetically mixed dark photon model. The framework includes two dark vector fields, $\chi_1$ and $\chi_2$, which are odd under a discrete $\mathbb{Z}_2$ symmetry. This symmetry forbids their kinetic mixing with $B_{\mu\nu}$ and ensures the stability of the lighter state. We retain two dimension-six effective operators \cite{Aebischer:2022wnl}. The two operators built from one hypercharge and two dark-vector field strengths, $B_\mu{}^{\nu}\chi_{a\nu}{}^\alpha\chi_{b\alpha}{}^\mu$ and $\widetilde{B}_\mu{}^{\nu}\chi_{a\nu}{}^\alpha\chi_{b\alpha}{}^\mu$, are antisymmetric under the interchange of the dark-vector indices $(a,b)$ and therefore vanish for $a=b$. Consequently, the interaction requires two distinct dark vector states, so that each operator involves three different vector fields. This approach differs from directly adding interactions between dark vector fields and $B_\mu$, as done in \cite{Farzan:2012kk,Farzan:2014foo}. In summary, the model features the following Lagrangian,
\begin{equation}\label{Lag}
    \begin{aligned}
        \mathcal{L} \supset &-\frac{1}{4} \chi_1^{\mu \nu} \chi_{1 \mu \nu} -\frac{1}{4} \chi_2^{\mu \nu} \chi_{2 \mu \nu} +\frac{m_{\chi_{1}}^2}{2} \chi_1^\mu \chi_{1 \mu}+\frac{m_{\chi_{2}}^2}{2} \chi_2^\mu \chi_{2 \mu} \\
        &+ C_{1} \, B_\mu^\nu \chi_{1 \nu}{ }^\alpha \chi_{2 \alpha}{ }^\mu + C_{2}\, \widetilde{B}_\mu^\nu \chi_{1 \nu}{ }^\alpha \chi_{2 \alpha}{ }^\mu,
    \end{aligned}
\end{equation}
where $\widetilde{B}_{\mu\nu} = \frac{1}{2}\epsilon_{\mu\nu\alpha\beta}B^{\alpha\beta}$,
with $\epsilon_{0123}=+1$ and $\chi_{i\mu\nu}
=\partial_\mu\chi_{i\nu}-\partial_\nu\chi_{i\mu}$ for $i=1,2$.
We leave the origin of the dark-vector masses unspecified.
For our benchmark, we take the two Wilson coefficients to be equal,
\begin{equation}\label{eq:Wilson_coefficients}
C_1=C_2=\frac{1}{\Lambda^2}.
\end{equation}
We assume $m_{\chi_1}<m_{\chi_2}$, so that $\chi_1$ is the
lightest $\mathbb{Z}_2$-odd state and is stable under the imposed
symmetry. The annihilation cross sections then depend on
$m_{\chi_1}$, $m_{\chi_2}$, and $\Lambda$.

The scale $\Lambda$ sets the common strength of the two Wilson
coefficients. In a UV completion, the coefficients at the matching
scale $M_{\rm UV}$ can be written as $C_i=c_i/M_{\rm UV}^2$,
where $c_i$ are dimensionless matching coefficients. A controlled
EFT expansion requires the relevant masses and hard momentum scales
to be well below $M_{\rm UV}$. We compute the line rates from
$t$- and $u$-channel $\chi_2$ exchange with two insertions of the
dimension-six operators. A single insertion of an allowed
dimension-eight contact operator can contribute to the same
annihilation amplitude at order $M_{\rm UV}^{-4}$. We assume that
such contact contributions are subleading over the kinematic range
considered. The resulting bounds on $\Lambda$ apply to this
two-operator benchmark.

\begin{figure}[ht!] 
    \centering
    \includegraphics[width=0.26\linewidth]{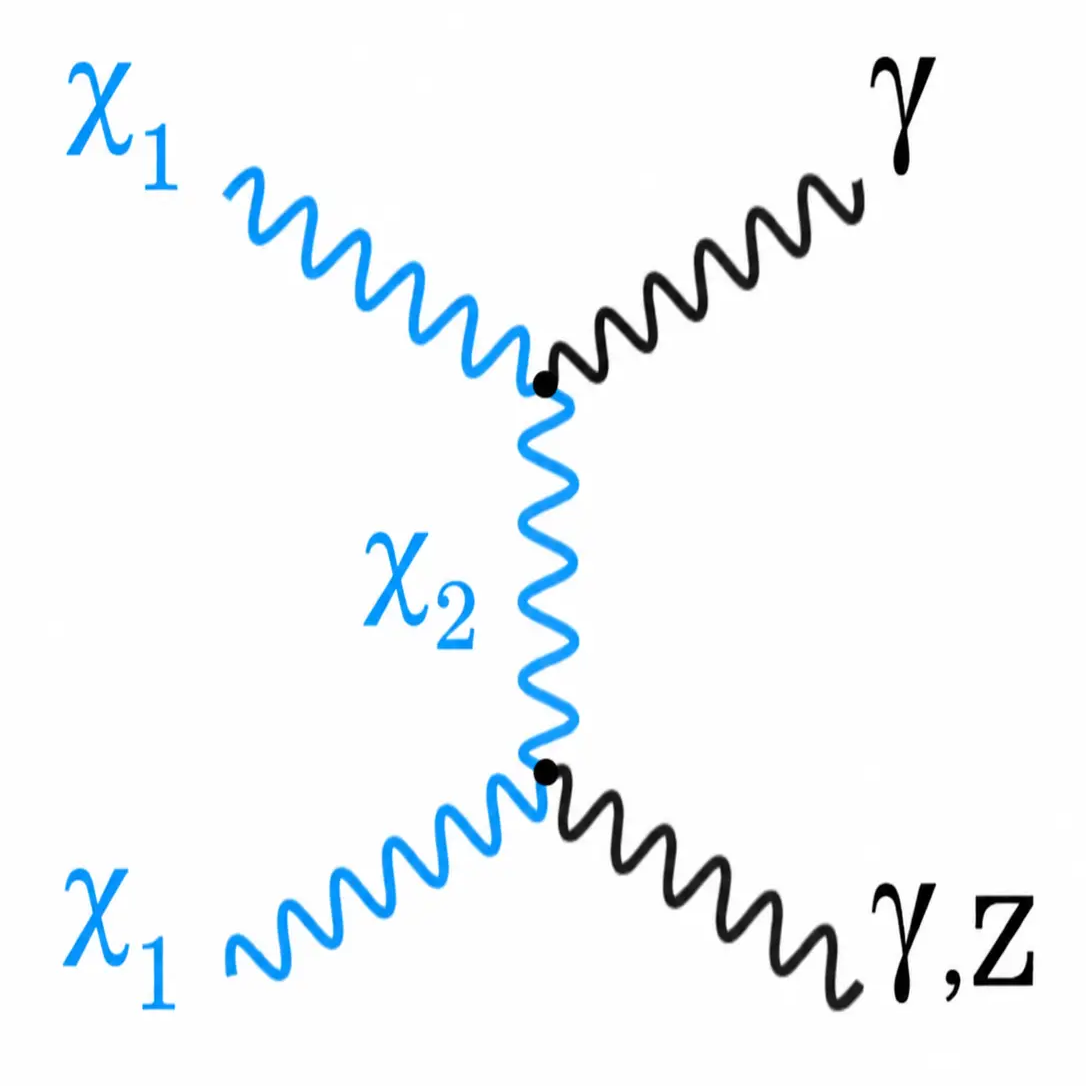}
    \caption{One of the two $\chi_2$-exchange diagrams contributing to annihilation into $\gamma\gamma$ and $\gamma Z$. The second diagram is obtained by interchanging the final-state legs.}
    \label{fig:diagrama}
\end{figure}

\newpage

\subsection{Gamma-ray lines}

There are several annihilation channels for the DM particle, but the relevant ones for our reasoning are $\gamma\gamma$ and $Z\gamma$. They give rise to the following annihilation cross-sections,

\begin{equation}\label{eq:111}
    \begin{aligned}
            \sigma(\chi_1\chi_1 \to \gamma Z) v &= \cos^2(\theta_W)\sin^2 (\theta_W) \left( C_{1}^2 + C_{2}^2\right)^2 \frac{m_{\chi_{1}}^6}{72\pi} \bigg[ \frac{5 \varrho^2}{\left( 1+\varrho \right)^2}  \\
            &\quad+v_{}^2\frac{\varrho^2(167+194\varrho+71\varrho^2)}{12(1+\varrho)^ 4} \bigg],
    \end{aligned}
\end{equation}
and

\begin{equation}
    \begin{aligned}
           \sigma(\chi_1\chi_1 \to \gamma\gamma) v &= \cos^4 (\theta_W) \left( C_{1}^2 + C_{2}^2\right)^2 \frac{m_{\chi_{1}}^6}{144\pi} \bigg[ \frac{5\varrho^2}{\left( 1+\varrho\right)^2} \\
           &\quad+v^2\frac{\varrho^2(167+194\varrho+71\varrho^2)}{12(1+\varrho)^ 4}\bigg],
    \end{aligned}
\end{equation}where $\varrho = m_{\chi_1}^2/m_{\chi_2}^2$, $v$ is the relative velocity, and $\theta_W$ is the Weinberg angle. Keeping the leading term in the relative-velocity expansion gives

\begin{equation}
\begin{aligned}
    \langle \sigma v\rangle_{\gamma Z}
    &\simeq \frac{5\cos^2(\theta_W)\sin^2(\theta_W)}{72\pi}
    \left(C_1^2+C_2^2\right)^2
    m_{\chi_1}^6\frac{\varrho^2}{(1+\varrho)^2} \\
    &= \frac{20\cos^2(\theta_W)\sin^2(\theta_W)}{72\pi}
    \frac{m_{\chi_1}^6}{\Lambda^8}
    \frac{\varrho^2}{(1+\varrho)^2},
\end{aligned}
\label{ec4.4new}
\end{equation}

and

\begin{equation}
\begin{aligned}
    \langle \sigma v\rangle_{\gamma\gamma}
    &\simeq \frac{5\cos^4(\theta_W)}{144\pi}
    \left(C_1^2+C_2^2\right)^2
    m_{\chi_1}^6\frac{\varrho^2}{(1+\varrho)^2} \\
    &= \frac{20\cos^4(\theta_W)}{144\pi}
    \frac{m_{\chi_1}^6}{\Lambda^8}
    \frac{\varrho^2}{(1+\varrho)^2}.
\end{aligned}
\label{ec4.4}
\end{equation}

\begin{figure}[ht!] 
         \centering
\includegraphics[width=0.765\textwidth]{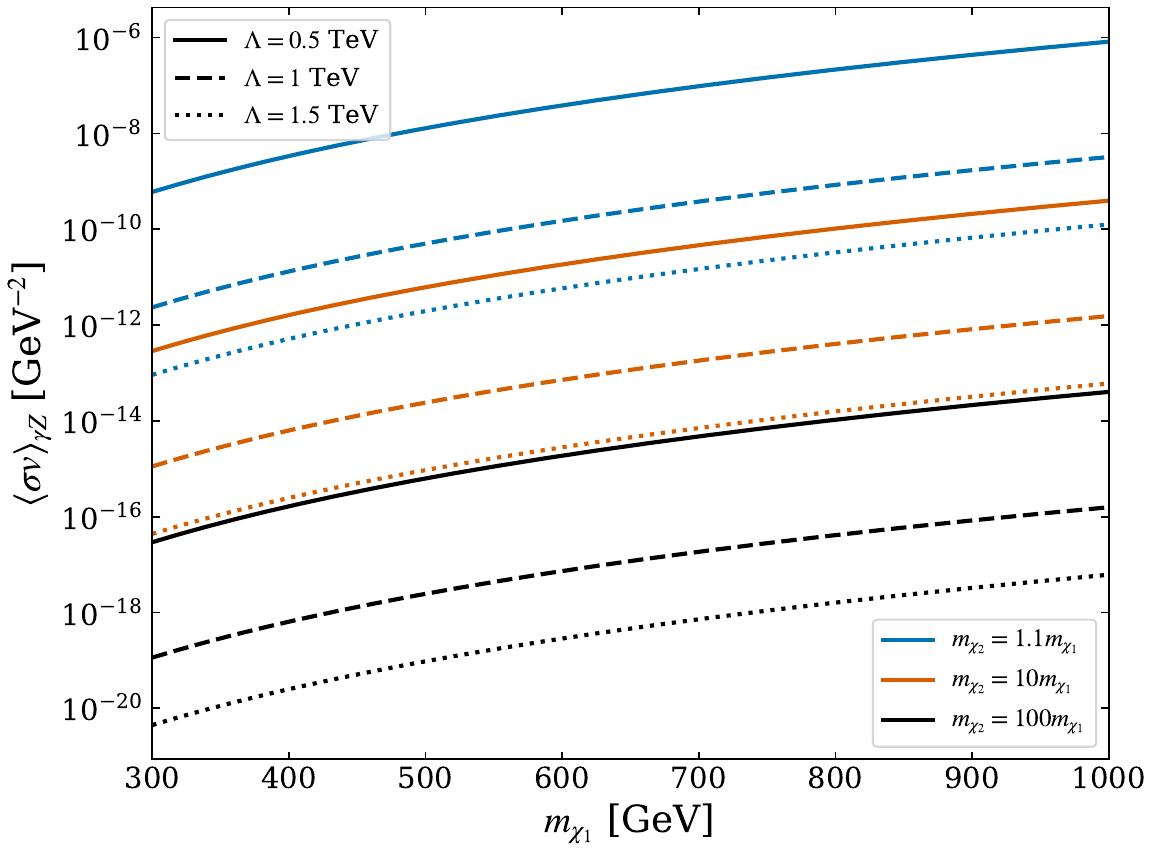}
     \caption{Annihilation cross section $\langle\sigma v\rangle_{\gamma Z}$ for different mass ratios and values of the effective scale $\Lambda$. Solid, dashed, and dotted curves correspond to $\Lambda = 0.5$, $1$, and $1.5~\mathrm{TeV}$, respectively.}
    \label{fig:cross-section-1}
\end{figure}

For simplicity, the expressions in Eqs.~\eqref{eq:111} and \eqref{ec4.4new} were evaluated in the limit $m_Z\rightarrow0$. This approximation is appropriate in the heavy DM regime, where $m_Z^2/(4m_{\chi_1}^2)\ll1$, a condition that is better satisfied for masses $m_{\chi_1}\geq300$~GeV. Within this mass range, the corrections associated with the finite mass of the $Z$ boson progressively decrease as $m_{\chi_1}$ increases. This can be verified in the Appendix~\ref{Appendix}, where the annihilation cross section into the $\gamma Z$ channel was computed considering $m_Z=91.1876$~GeV, at tree level and at leading order in the relative-velocity expansion. For $m_{\chi_1}=300$~GeV and $m_{\chi_2}/m_{\chi_1}=1.1$, the ratio $R_Z$ indicates a correction of approximately $11\%$, which decreases to about $1\%$ for $m_{\chi_1}=1$~TeV. For this reason, we restrict the annihilation cross section for the $\gamma Z$ channel shown in Figure~\ref{fig:cross-section-1} to masses $m_{\chi_1}\geq300$~GeV.

\begin{figure}[ht!] 
         \centering
\includegraphics[width=0.765\textwidth]{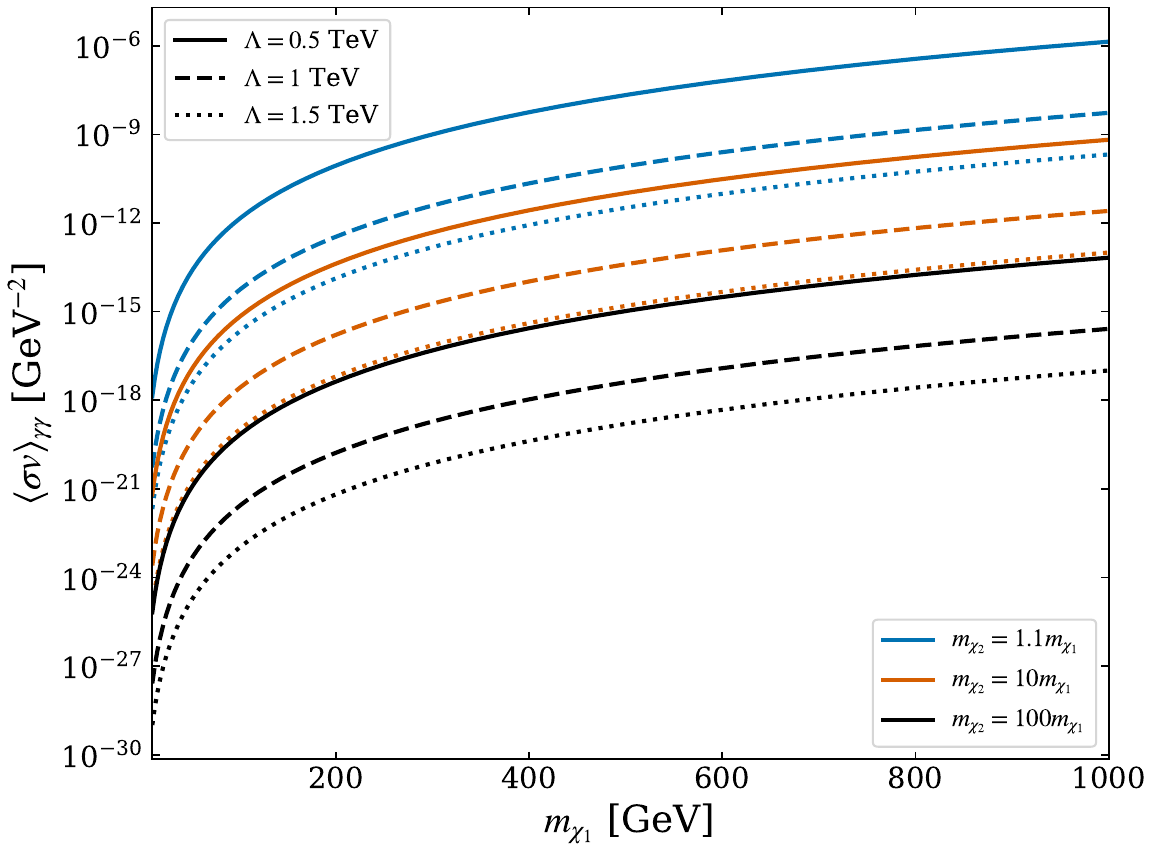}
     \caption{Annihilation cross section $\langle\sigma v\rangle_{\gamma\gamma}$ for different mass ratios and values of the effective scale $\Lambda$. Solid, dashed, and dotted curves correspond to $\Lambda = 0.5$, $1$, and $1.5$ TeV, respectively. }
    \label{fig:cross-section-2}
\end{figure}

This Figure shows $\langle\sigma v\rangle_{\gamma Z}$ as a function of $m_{\chi_1}$. Since $\varrho=m_{\chi_{1}}^{2}/m_{\chi_{2}}^{2}$, larger values of the mass ratio $m_{\chi_{2}}/m_{\chi_{1}}$ correspond to smaller values of $\varrho$. Consequently, the factor $\varrho^{2}/(1+\varrho)^{2}$ decreases, suppressing the annihilation cross section. However, this suppression is overcome by the $m_{\chi_{1}}^{6}$ dependence, which drives the strong increase of the annihilation cross section with $m_{\chi_{1}}$. In addition, as we increase $\Lambda$, we suppress the interaction strength and consequently the annihilation cross-section. Similarly, Figure~\ref{fig:cross-section-2} presents $\langle\sigma v\rangle_{\gamma\gamma}$ as a function of $m_{\chi_1}$, exhibiting the same dependence on the model parameters as the $\gamma Z$ channel. In the $m_Z \to 0$ limit, the two annihilation cross sections are related by $\langle \sigma v \rangle_{\gamma Z} = 2\tan^2\theta_W\,\langle \sigma v \rangle_{\gamma\gamma}$, independently of $\varrho$ and $\Lambda$. 

Given that $\langle \sigma v \rangle \propto \Lambda^{-8}$, the impact of the corrections associated with the finite mass of the $Z$ boson is considerably smaller on the lower bounds on $\Lambda$ that will be presented in the results section. For instance, at $m_{\chi_1}=150$~GeV, when both lines are treated as indistinguishable, accounting for the physical mass of the $Z$ boson reduces the lower bounds on $\Lambda$ by approximately $1.13\%$ and $1.31\%$ for $m_{\chi_2}/m_{\chi_1}=1.1$ and $2$, respectively. As expected, these corrections decrease further as $m_{\chi_1}$ increases. These results are summarized in Table~\ref{tab:finite_mZ} of Appendix~\ref{Appendix}. Consequently, for our subsequent phenomenological analysis of $\Lambda$, we retain the $m_Z\rightarrow 0$ approximation without imposing an additional mass cutoff at $300$~GeV. Before presenting the current and projected limits from gamma-ray line searches, we examine how the instrumental energy resolution affects the ability to distinguish between the two spectral lines.

\vspace{0.2cm}

\newpage


\subsection{Energy Resolution}

Gamma-ray telescopes such as Fermi-LAT, H.E.S.S., and CTAO have a finite energy resolution. Therefore, depending on the DM mass, those instruments cannot distinguish a $\gamma\gamma$ from a $\gamma Z$ line. The vector DM model presented above includes both signals, but the photon energy in the final state can vary widely with DM mass. In summary, we get,

\begin{align}
E_{\gamma \gamma} &= m_{\chi_1}, \\
E_{\gamma Z} &= m_{\chi_1} - \frac{m_Z^2}{4m_{\chi_1}}.
\end{align}

Taking $m_{\chi_1}=100$~GeV, the $\gamma\gamma$ line features a photon  with energy $E_{\gamma\gamma}=100$~GeV, but for the $\gamma Z$ line, the energy of the photon is $E_{\gamma Z}=79$~GeV. Hence, considering an energy resolution $\Delta E/E= 10\%$, such gamma-ray telescopes could, in principle,  discriminate between the two. However, their relative energy separation, $(E_{\gamma\gamma}-E_{\gamma Z})/E_{\gamma\gamma}=m_Z^2/(4m_{\chi_1}^2)$, decreases as the DM mass increases, eventually becoming smaller than the instrumental energy resolution. Therefore, the gamma-ray line signal from a model containing $\gamma\gamma$ and $\gamma Z$ lines should be written as \cite{Baumgart:2023pwn},

\begin{equation}
\left< \sigma \, v_{} \right>_{\rm line} = \left< \sigma_{\chi_{1} \chi_{1} \rightarrow \gamma \gamma} \,v \right> + \frac{1}{2}\left< \sigma_{\chi_{1} \chi_{1} \rightarrow \gamma Z} \,v \right>   \Theta \left[ \frac{\Delta E}{E} - \frac{m_Z^2}{4m_{\chi_{1}}^2} \right],
\label{Eqsv}
\end{equation}

where $\Theta$ denotes the Heaviside step function and the factor of $1/2$ accounts for the different photon multiplicities of the two annihilation channels. This prescription approximates the gradual transition between resolved and unresolved spectral lines.

The energy resolution is not fixed and is actually energy-dependent. Fermi-LAT features an energy resolution of around $5\%$ for gamma-ray energies below $130$~GeV, and $10\%$ for larger energies \cite{Fermi-LAT:2012ugx}. For H.E.S.S., the recent gamma-ray line search adopts an energy resolution of $10\%$ above $300$~GeV \cite{HESS:2026ila}. Concerning CTAO, the energy resolution is comparatively poorer at the lowest energies because the Cherenkov light yield is lower and shower reconstruction is less precise. Typical performance from design Monte Carlo studies shows that $\Delta E/E\sim20\%$ for energies much below 1~TeV \cite{Maier:2019afm}, improving to $10\%$ for energies above 1~TeV \cite{CTA2011,CTAConsortium:2017dvg}. As we focus on DM masses above a few hundred GeV, we assume, for simplicity, that the gamma-ray instruments have a $10\%$ energy resolution. In the next section, we use Eq.~\eqref{Eqsv} together with current and projected gamma-ray line limits to derive lower bounds on $\Lambda$.

\section{Results}\label{Results}

\begin{figure}[ht!]
    \centering
    \includegraphics[width=0.795\linewidth]{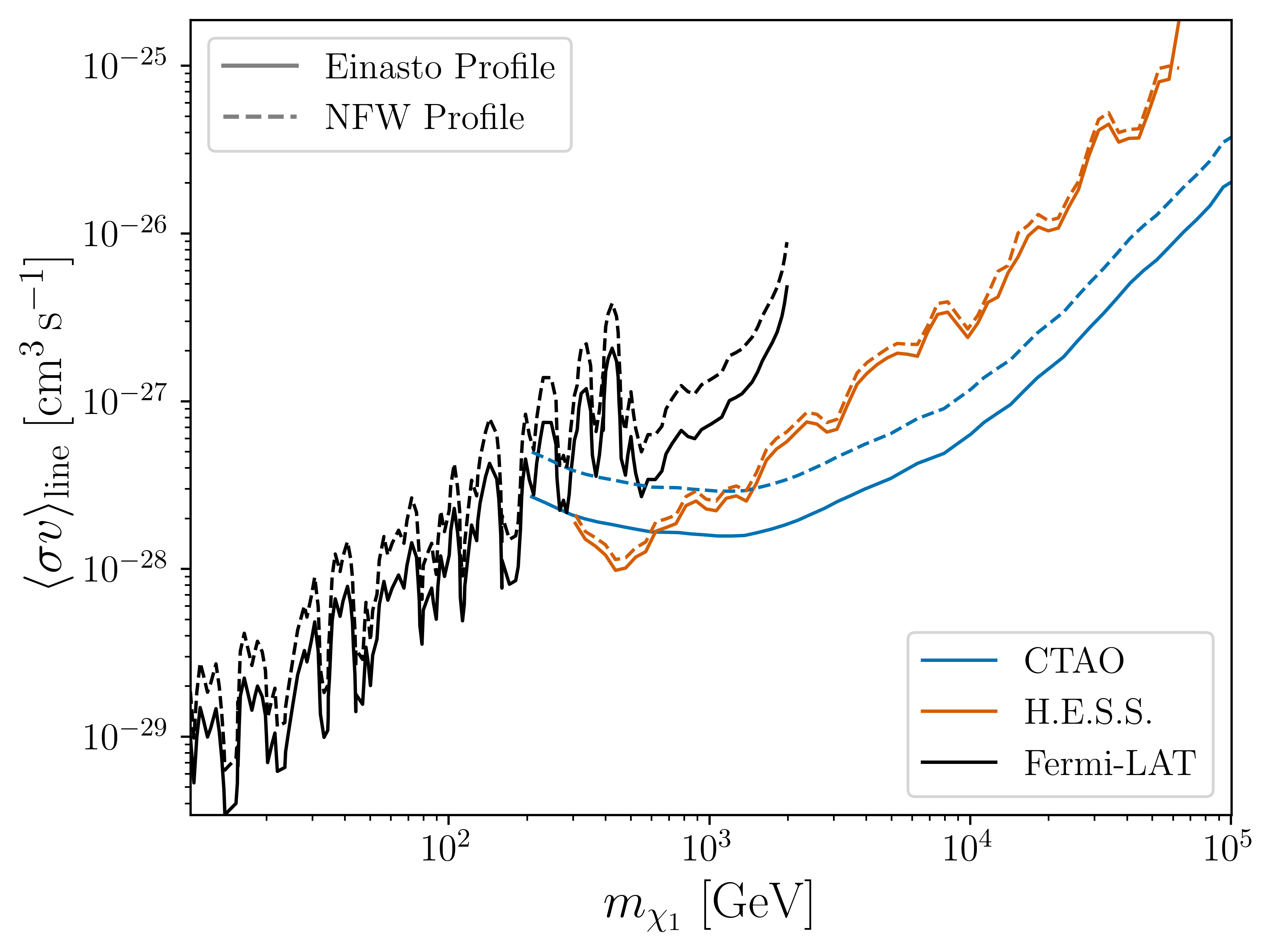}
    \caption{Compilation of the $95\%$ C.L. upper limits on the DM annihilation cross section into gamma-ray lines from Fermi-LAT~\cite{Foster:2022nva} and H.E.S.S.~\cite{HESS:2026ila}, together with the median expected $95\%$ C.L. upper limits from CTAO~\cite{CTAO:2024wvb}, for the Einasto and NFW density profiles.}
    \label{fig:sigmav_New}
\end{figure}

The experimental limits on the DM annihilation cross section into gamma-ray lines stemming from the Fermi-LAT and H.E.S.S. telescopes, together with the projected sensitivity of CTAO, are summarized in Figure~\ref{fig:sigmav_New}. As Fermi-LAT searches for spectral lines in the $10$~GeV to $2$~TeV energy range \cite{Foster:2022nva}, it could access an unexplored energy window by H.E.S.S. and CTAO instruments. H.E.S.S. looked for monoenergetic spectral lines in the energy range from 300 GeV to 70 TeV \cite{HESS:2026ila}, thus complementary to Fermi-LAT. The CTAO collaboration assessed its projected sensitivity in an energy window similar to that of H.E.S.S., extending up to $100$~TeV~\cite{CTAO:2024wvb}. It is also evident that these three instruments are essential for covering different DM mass ranges. The CTAO projection is more sensitive than the observed H.E.S.S. limit for DM masses above approximately $1$--$2$~TeV. 

The Einasto DM density profile typically has a larger $J_\Omega$ in the inner degrees of the Galactic Center compared with the NFW profile (see, e.g., Table~1 of \cite{CTAO:2024wvb}). It is important to have that in mind, because the larger the $J_\Omega$, the larger the expected gamma-ray flux from DM annihilation. Consequently, in the absence of signals, the stronger the resulting constraint on the annihilation cross section. Assuming an NFW profile, the current and projected limits weaken as exhibited in the dashed lines in Figure~\ref{fig:sigmav_New}. The CTAO collaboration investigated the impact of an NFW profile on its projected sensitivity relative to the benchmark Einasto profile (see Figure~10 of Ref.~\cite{CTAO:2024wvb}). We estimate the NFW sensitivity by rescaling the published Einasto projection using the ratio of the integrated $J$ factors for the inner $2^\circ$ in Table~1 of Ref.~\cite{CTAO:2024wvb}. This approximation neglects differences in the spatial weighting of the signal and background in the likelihood analysis. The fiducial limits of Ref.~\cite{Foster:2022nva}, obtained with Fermi-LAT data, assume an NFW profile and use masked annuli extending to $30^\circ$ from the Galactic Center. The Einasto curve in Figure~\ref{fig:sigmav_New} is an illustrative rescaling based on the $J_{\mathrm{ROI}}$ ratio in the inner $2^\circ$. A profile-specific limit would require refitting the spatial template over the original region of interest. In summary, the Einasto profile yields stronger current and projected limits due to a larger $J_\Omega$.

In the particular case of H.E.S.S., we adopt the upper limits reported in the left and right panels of Figure~1 of Ref.~\cite{HESS:2026ila} for the Einasto and NFW profiles, respectively. The left panel considers the $\gamma\gamma$ final state, while the right panel explicitly accounts for the combined line contribution $\langle\sigma v\rangle_{\rm line}=\langle\sigma v\rangle_{\gamma\gamma}+\frac{1}{2}\langle\sigma v\rangle_{\gamma Z}$. Both are compatible with Eq.~\eqref{Eqsv} over the DM mass range covered by H.E.S.S., within the approximation of indistinguishable lines.

\vspace{0.2cm}

\begin{figure}[ht!]
    \centering
    \includegraphics[width=0.795\linewidth]{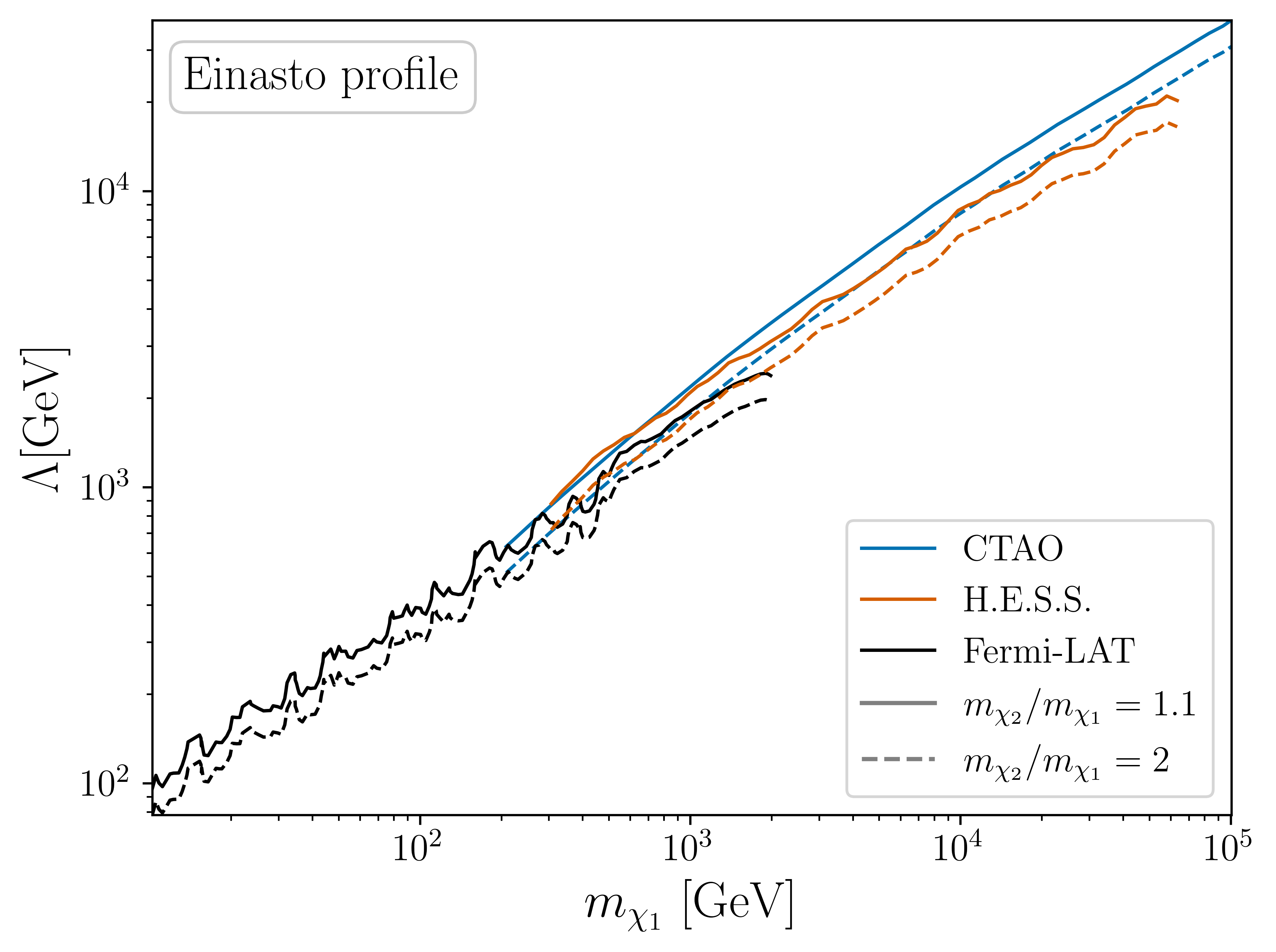}
    \caption{Current and projected $95\%$ C.L. lower bounds on $\Lambda$ as a function of $m_{\chi_1}$ derived from Fermi-LAT and H.E.S.S. data and the projected sensitivity of CTAO, assuming an Einasto profile. Solid and dashed lines correspond to $m_{\chi_2}/m_{\chi_1}=1.1$ and $2$, respectively.}
    \label{fig:Lambda}
\end{figure}

Comparing the annihilation cross section derived in Section~\ref{VDM} with the current and projected limits presented in  Figure ~\ref{fig:sigmav_New}, we derived constraints on the total annihilation cross section into gamma-ray lines, taking into account the energy resolution of the experiments (see Eq.~\eqref{Eqsv}). The cross-section depends on the DM mass, mass ratio $m_{\chi_{2}}/m_{\chi_{1}}$, and the effective energy scale $\Lambda$. Thus, we can map these limits to the $\Lambda$ vs DM mass plane for a given mass ratio, as we did in Figure \ref{fig:Lambda}. From this result, we conclude that the larger the mass ratio $m_{\chi_2}/m_{\chi_1}$, the dimmer the gamma-ray line signal and consequently, the weaker the limit on $\Lambda$. This is a direct consequence of Eqs.\eqref{ec4.4new} and \eqref{ec4.4}.

\newpage

In Tables~\ref{tab:Firstnew}–\ref{tab:Secondnew}, we summarize the current and projected lower bounds on $\Lambda$ for different DM masses and mass ratios to facilitate comparisons between instruments and assess the impact of adopting alternative DM density profiles. Figure~\ref{fig:sigmav_New} allows us to grasp the difference in sensitivity of the gamma-ray telescopes, but in Figure~\ref{fig:Lambda} this is not so obvious. A difference in the sensitivity to the DM annihilation cross-section by a factor of a few leads to a relatively small difference in reach to the effective energy scale $\Lambda$ due to Eq.\eqref{ec4.4new} and Eq.\eqref{ec4.4}. For this reason, we precisely quantify this change in sensitivity in Tables \ref{tab:Firstnew} and \ref{tab:Secondnew}. In particular, these tables consider DM masses of $300$, $1000$, and $2000$ GeV, with mass ratios $m_{\chi_2}/m_{\chi_1}=1.1$ and $m_{\chi_2}/m_{\chi_1}=2$ in each case.

\vspace{0.3cm}

\begin{table}[h]
\centering
\parbox{.48\linewidth}{
\begin{tabular}{|c|c|c|}
\hline
\multicolumn{3}{|c|}{NFW profile} \\
\hline
Experiment & $m_{\chi_1}\ [\rm GeV]$ & $\Lambda$ $[\rm GeV]$ \\
\hline
Fermi & 300 & $7.128\times10^{2}$\\
\hline
H.E.S.S. & 300 & $8.479\times10^{2}$\\
\hline
CTAO & 300 & $7.910\times10^{2}$\\
\hline
Fermi & 1000 & $1.672\times10^{3}$\\
\hline
H.E.S.S. & 1000 & $2.052\times10^{3}$\\
\hline
CTAO & 1000 & $2.020\times10^{3}$\\
\hline
Fermi & 2000 & $2.198\times10^{3}$\\
\hline
H.E.S.S. & 2000 & $3.067\times10^{3}$\\
\hline
CTAO & 2000 & $3.331\times10^{3}$\\
\hline
\end{tabular}
}
\hfill
\parbox{.48\linewidth}{
\begin{tabular}{|c|c|c|}
\hline
\multicolumn{3}{|c|}{Einasto profile} \\
\hline
Experiment & $m_{\chi_1}\ [\rm GeV]$ & $\Lambda$ $[\rm GeV]$ \\
\hline
Fermi & 300 & $7.698\times10^{2}$\\
\hline
H.E.S.S. & 300 & $8.608\times10^{2}$\\
\hline
CTAO & 300 & $8.543\times10^{2}$\\
\hline
Fermi & 1000 & $1.806\times10^{3}$\\
\hline
H.E.S.S. & 1000 & $2.087\times10^{3}$\\
\hline
CTAO & 1000 & $2.181\times10^{3}$\\
\hline
Fermi & 2000 & $2.373\times10^{3}$\\
\hline
H.E.S.S. & 2000 & $3.119\times10^{3}$\\
\hline
CTAO & 2000 & $3.598\times10^{3}$\\
\hline
\end{tabular}
}
\caption{Current and projected lower limits on the energy scale $\Lambda$ with $m_{\chi_{2}}=1.1 m_{\chi_{1}}$ for different DM masses considering NFW profile (left) and Einasto profile (right).}
\label{tab:Firstnew}
\end{table}

\newpage

\begin{table}[h]
\centering
\parbox{.48\linewidth}{
\begin{tabular}{|c|c|c|}
\hline
\multicolumn{3}{|c|}{NFW profile} \\
\hline
Experiment & $m_{\chi_1}\ [\rm GeV]$ & $\Lambda$ $[\rm GeV]$ \\
\hline
Fermi & 300 & $5.812\times10^{2}$\\
\hline
H.E.S.S. & 300 & $6.913\times10^{2}$\\
\hline
CTAO & 300 & $6.450\times10^{2}$\\
\hline
Fermi & 1000 & $1.363\times10^{3}$\\
\hline
H.E.S.S. & 1000 & $1.673\times10^{3}$\\
\hline
CTAO & 1000 & $1.647\times10^{3}$\\
\hline
Fermi & 2000 & $1.792\times10^{3}$\\
\hline
H.E.S.S. & 2000 & $2.501\times10^{3}$\\
\hline
CTAO & 2000 & $2.716\times10^{3}$\\
\hline
\end{tabular}
}
\hfill
\parbox{.48\linewidth}{
\begin{tabular}{|c|c|c|}
\hline
\multicolumn{3}{|c|}{Einasto profile} \\
\hline
Experiment & $m_{\chi_1}\ [\rm GeV]$ & $\Lambda$ $[\rm GeV]$ \\
\hline
Fermi & 300 & $6.277\times10^{2}$\\
\hline
H.E.S.S. & 300 & $7.018\times10^{2}$\\
\hline
CTAO & 300 & $6.966\times10^{2}$\\
\hline
Fermi & 1000 & $1.472\times10^{3}$\\
\hline
H.E.S.S. & 1000 & $1.702\times10^{3}$\\
\hline
CTAO & 1000 & $1.779\times10^{3}$\\
\hline
Fermi & 2000 & $1.935\times10^{3}$\\
\hline
H.E.S.S. & 2000 & $2.543\times10^{3}$\\
\hline
CTAO & 2000 & $2.934\times10^{3}$\\
\hline
\end{tabular}
}
\caption{Current and projected lower limits on the energy scale $\Lambda$ with $m_{\chi_{2}}=2 m_{\chi_{1}}$ for different DM masses considering NFW profile (left) and Einasto profile (right).}
\label{tab:Secondnew}
\end{table}

\begin{figure*}[ht!]
    \centering

    \begin{subfigure}[t]{0.85\textwidth}
        \centering
        \makebox[\linewidth][c]{%
            \hspace*{-0.03\linewidth}%
            \includegraphics[width=0.94\linewidth]{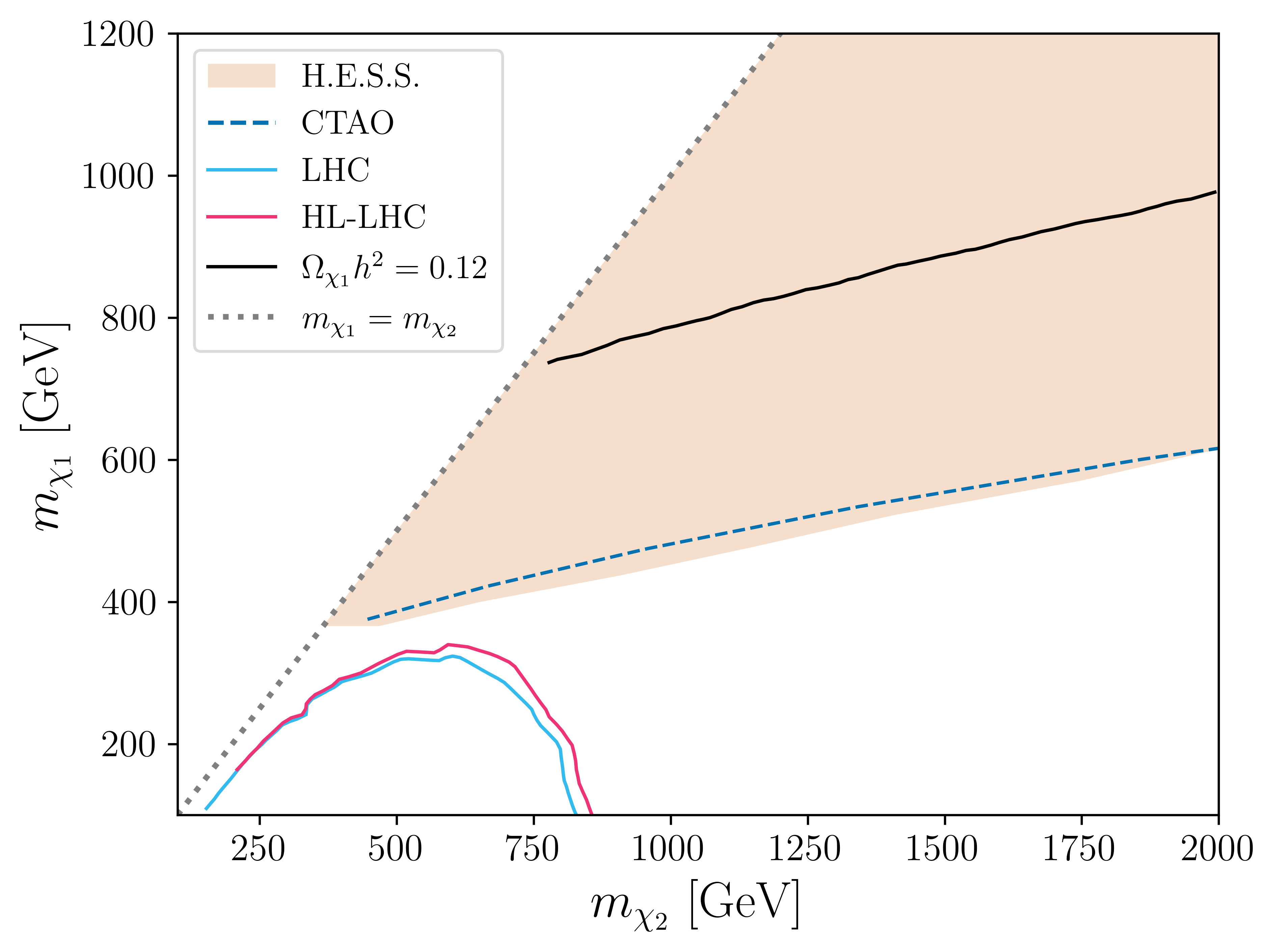}%
            \hspace*{0.03\linewidth}}
        \caption{Single-SR analysis.}
        \label{fig:comparison_top}
    \end{subfigure}

    \vspace{0.3cm}

    \begin{subfigure}[t]{0.85\textwidth}
        \centering
        \makebox[\linewidth][c]{%
            \hspace*{-0.03\linewidth}%
            \includegraphics[width=0.94\linewidth]{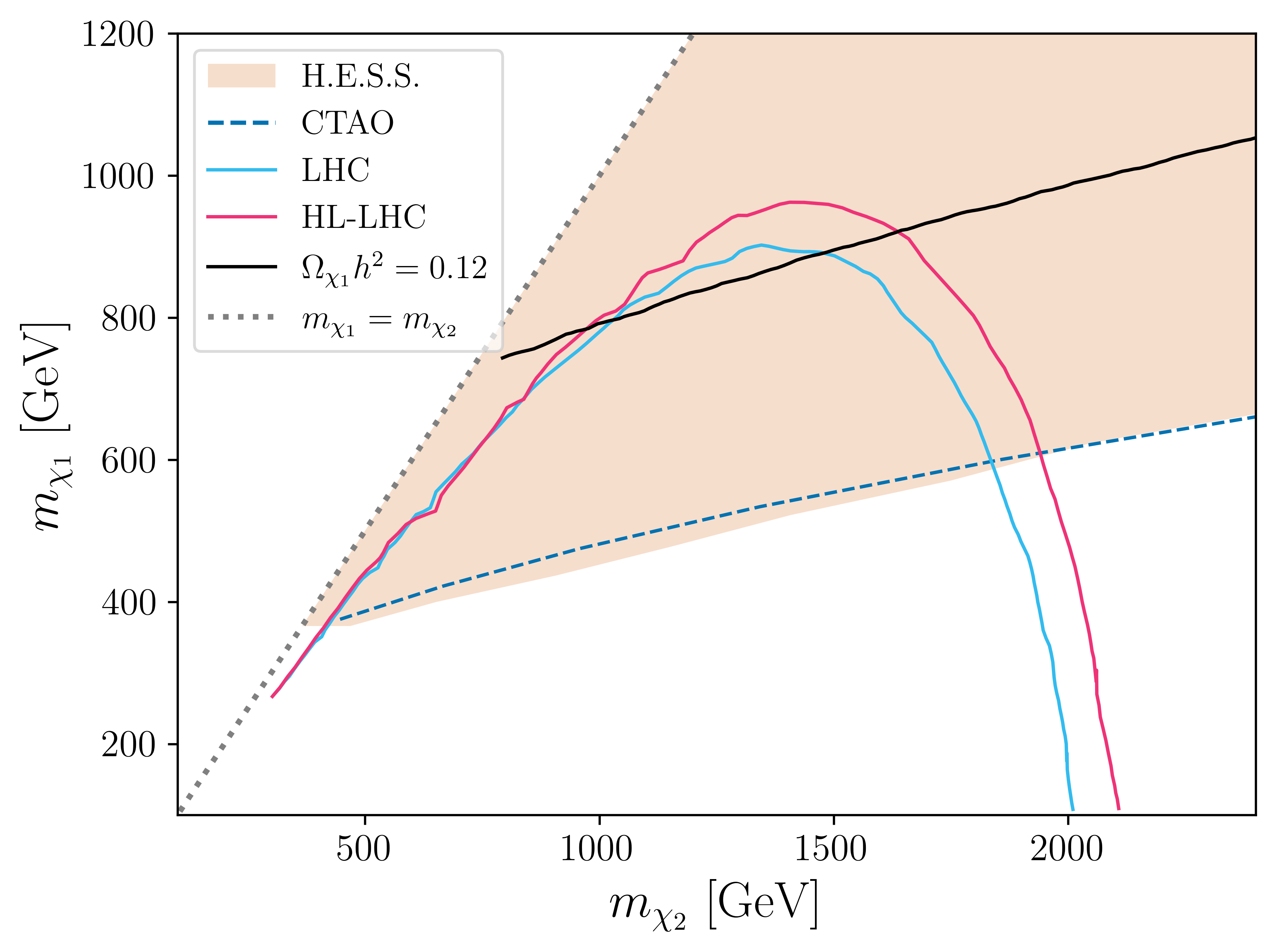}%
            \hspace*{0.03\linewidth}}
        \caption{Three-SR analysis.}
        \label{fig:comparison_bottom}
    \end{subfigure}

    \caption{Comparison of the current H.E.S.S. and projected CTAO $95\%$ C.L. gamma-ray constraints with the expected LHC and HL-LHC sensitivities in the $(m_{\chi_2},m_{\chi_1})$ plane, assuming a fixed energy scale of $\Lambda=1$~TeV. The orange shaded region represents the parameter space excluded by H.E.S.S., while the blue dashed curve indicates the projected CTAO sensitivity, both assuming an Einasto dark matter density profile. The cyan and magenta curves correspond to the median expected 95\% C.L. upper-limit contours, defined by $\mu_{95}^{\mathrm{exp}}=1$, for the LHC and HL-LHC, respectively, with integrated luminosities of $\mathcal{L}=139$~fb$^{-1}$ and $\mathcal{L}=3000$~fb$^{-1}$ at $\sqrt{s}=13.6$~TeV. The black curve represents the thermal relic abundance $\Omega_{\chi_{1}} h^2=0.12$. The collider and relic abundance results are taken from Ref.~\cite{doAmaralCoutinho:2026orm}.}
    \label{fig:comparisonC}
\end{figure*}

Having quantified the current and projected lower bounds on $\Lambda$ for different DM masses and density profiles, we investigate the complementarity between indirect detection and collider searches within the same two-vector dark matter model, fixing $\Lambda=1$~TeV. To interpret the LHC and HL-LHC constraints presented in Figure~\ref{fig:comparisonC}, we introduce the signal-strength modifier $\mu=\sigma/\sigma_{\mathrm{th}}$, where $\sigma_{\mathrm{th}}$ denotes the theoretical signal cross section (for further details, see Ref.~\cite{doAmaralCoutinho:2026orm}). Parameter points satisfying $\mu_{95}^{\mathrm{exp}}<1$ are expected to be excluded.

The results shown in Figure~\ref{fig:comparisonC} indicate that the observed H.E.S.S. limits are slightly more stringent than the projected CTAO constraints within the parameter space considered. Although CTAO is expected to outperform H.E.S.S. at higher DM masses, as shown in Figure~\ref{fig:sigmav_New}, here we focus on the lower mass range relevant for comparison with collider searches. Furthermore, the positive slope of the current and projected exclusion boundaries derived from gamma-ray searches is consistent with the decrease in the annihilation cross section as $m_{\chi_2}$ increases, for a fixed $m_{\chi_1}$. The complementarity with collider searches depends on the analysis strategy and is more evident in the analysis with three signal regions (SRs). 

The thermal relic abundance contour corresponding to $\Omega_{\chi_1}h^2=0.12$, obtained in Ref.~\cite{doAmaralCoutinho:2026orm}, lies within the region excluded by H.E.S.S. for the benchmark considered. The reference also identifies regions where $\chi_1$ constitutes only a fraction of the observed DM abundance. If $\chi_1$ constitutes a fraction $f_{\chi_1}=\Omega_{\chi_1}/\Omega_{\rm DM}$ of the total DM abundance and follows the same spatial distribution, the predicted gamma-ray flux is suppressed by a factor of $f_{\chi_1}^2$, thereby weakening the indirect detection constraints. Collider sensitivities, in contrast, are independent of the cosmological abundance of $\chi_1$.

\clearpage

\section{Conclusions}\label{Conclusions}

We used gamma-ray line limits from 14 years of Fermi-LAT data and $546~\mathrm{h}$ of H.E.S.S. observations, together with the projected CTAO sensitivity for $500~\mathrm{h}$ of exposure to the Galactic Center, to test a two-vector dark matter model. In this model, the dark states $\chi_1$ and $\chi_2$ interact through effective hypercharge operators governed by the scale $\Lambda$. After computing the annihilation cross-section in terms of the relevant quantities, the mass of the lighter dark state, the mass ratio $m_{\chi_2}/m_{\chi_1}$, and $\Lambda$, we compared our findings with the current and projected limits from these gamma-ray instruments to derive lower bounds on the effective energy scale for different benchmark points. 
In Tables \ref{tab:Firstnew} and \ref{tab:Secondnew}, we summarize our findings for $m_{\chi_2}/m_{\chi_1}=1.1$ and $2$, respectively, considering different DM density profiles. At $m_{\chi_1}=1$~TeV, the current H.E.S.S. limits and the projected CTAO sensitivity yield comparable lower bounds on $\Lambda$. For $m_{\chi_2}/m_{\chi_1}=1.1$, H.E.S.S. provides a slightly stronger constraint for the NFW profile, with $\Lambda \gtrsim 2.05$~TeV, whereas CTAO is expected to provide a stronger constraint for the Einasto profile, reaching $\Lambda \gtrsim 2.18$~TeV in the absence of a signal. As the DM mass increases, the projected reach of CTAO on the effective energy scale $\Lambda$ exceeds that of H.E.S.S. by a wider margin, as illustrated by the results at $m_{\chi_1}=2$~TeV for all the density profiles and mass ratios considered. Published Fermi-LAT line limits extend down to $10~\mathrm{GeV}$ in photon energy, below the range covered by the CTAO projection used here.
Finally, we investigated the complementarity between gamma-ray searches and the expected LHC and HL-LHC sensitivities within the same two-vector DM model. Taken together, all these results highlight CTAO as a promising instrument for probing vector DM over a broad mass range, from hundreds of GeV to several TeV.

\section*{Acknowledgments}

The authors thank Jacinto P. Neto, Lucia Angel, and Matheus Maia A. Paixão for inspiring discussions. This study was financed in part by the \textit{Coordenação de Aperfeiçoamento de Pessoal de Nível Superior} -- Brasil (CAPES) -- Finance Code 001. FSQ thanks CERN and the Max Planck Institute for Nuclear Physics (MPIK) for their hospitality and support in carrying out part of this work. LG acknowledges the hospitality and infrastructure of the Department of Physics at ETH Zurich during her doctoral research stay, funded by the CAPES PDSE program. VP acknowledges the financial support from \textit{Conselho Nacional de Desenvolvimento Científico e Tecnológico} (CNPq) through a doctoral sandwich fellowship for his research stay at the MPIK. VP also thanks CERN and MPIK for their hospitality during his research visits, which contributed to the development of this work. VP is grateful to Caso. AR was partially supported by the \textit{Move La América} CAPES program, and by ANID FONDECYT Regular No. 1230110. FSQ is supported by the Humboldt Foundation (Friedrich Wilhelm Bessel Research Award), the Simons Foundation, Simons Foundation (Award Number: 1023171-RC), CNPq 403521/2024-6, 408295/2021-0, 406919/2025-9, 351851/2025-9, FAPESP grants 2021/01089-1, 2023/01197-4, ICTP-SAIFR 2021/14335-0, and the ANID-Millennium Science Initiative Program ICN2019\_044. This work is partially funded by FINEP under project 213/2024 and was carried out in part through the IIP cluster \textit{bulletcluster}.

\appendix

\section*{Appendix A}
\refstepcounter{section}
\label{Appendix}
\addcontentsline{toc}{section}{Appendix A}

\subsection*{Finite $Z$-boson mass corrections}

We compute the annihilation cross section for the process $\chi_1\chi_1\rightarrow\gamma Z$ retaining the physical mass of the $Z$ boson, at tree level and at leading order in the relative-velocity expansion. The interaction vertices $\chi_1\chi_2\gamma$ and $\chi_1\chi_2Z$ were obtained from the Lagrangian in Eq.~\eqref{Lag} using FeynRules~\cite{Alloul:2013bka}, while the generation and evaluation of the amplitudes were performed using FeynArts~\cite{Hahn:2000kx} and FeynCalc~\cite{Shtabovenko:2016sxi,Shtabovenko:2020gxv}, respectively.

\newpage

To express the interaction vertices in a compact form, we define the antisymmetric tensor

\begin{equation*}
    F^{\mu\nu}(k,\varepsilon)
    = k^\mu\varepsilon^\nu-k^\nu\varepsilon^\mu,
\end{equation*}
and its dual,
\begin{equation*}
    \widetilde F_{\mu\nu}(k,\varepsilon)
    =
    \frac{1}{2}\epsilon_{\mu\nu\rho\sigma}
    F^{\rho\sigma}(k,\varepsilon).
\end{equation*}

In the following, $(p,u)$ and $(k,\varepsilon_V)$ denote the four-momentum and polarization vector of the incoming $\chi_1$ particle and the outgoing gauge boson $V=\gamma,Z$, respectively. The four-momentum carried by the internal $\chi_2$ line is $q=p-k$, and $b_\lambda$ denotes a basis vector with components $b_\lambda^\mu=\delta^\mu_\lambda$.

Considering the electroweak decomposition of the hypercharge field $B_{\mu}$, the vertices associated with the photon and the $Z$ boson can be expressed in terms of the current

\begin{equation}
    J_{\lambda}^{(V)}
    =
    \kappa_V
    T_{\mu\nu}(k,\varepsilon_V)
    F^{\nu\alpha}(p,u)
    g_{\alpha\beta}
    F^{\beta\mu}(q,b_\lambda),
\end{equation}

where an overall phase has been omitted. Here, 

\begin{equation*}
    T_{\mu\nu}(k,\varepsilon_V)
    =
    C_1F_{\mu\nu}(k,\varepsilon_V)
    +
    C_2\widetilde F_{\mu\nu}(k,\varepsilon_V),
\end{equation*}

and

\begin{equation*}
    \kappa_V=
    \begin{cases}
        \cos\theta_W, & V=\gamma,\\
        -\sin\theta_W, & V=Z.
    \end{cases}
\end{equation*}

The two interaction currents are contracted through the Proca propagator of the massive vector field $\chi_2$,

\begin{equation}
    D^{\mu\nu}(q)=
    \frac{-i}{q^2-m_{\chi_2}^2+i\epsilon}
    \left(
        g^{\mu\nu}
        -\frac{q^\mu q^\nu}{m_{\chi_2}^2}
    \right).
    \label{eq:Proca_propagator}
\end{equation}

Since the interaction currents satisfy the transversality condition

\begin{equation*}
    q^\lambda J_\lambda^{(V)}=0,
    \label{eq:current_transversality}
\end{equation*}

the term proportional to $q^\mu q^\nu$ in the propagator does not contribute to the annihilation amplitude.

The amplitudes corresponding to the $t$- and $u$-channel diagrams are summed coherently. The squared amplitude is averaged over the nine initial polarization configurations and summed over the physical polarizations of the final states, including the two transverse polarizations of the photon and the two transverse and one longitudinal polarization of the $Z$ boson.

To simplify the resulting expression, we introduce the dimensionless variables

\begin{equation*}
    x=\frac{m_Z^2}{4m_{\chi_1}^2},
    \qquad
    r=\frac{m_{\chi_2}}{m_{\chi_1}}.
\end{equation*}

In the limit of vanishing relative velocity, the annihilation cross section times the relative velocity is given by

\begin{equation}
    \left.\sigma v\right|_{v\rightarrow0}
    =
    \frac{1-x}{32\pi m_{\chi_1}^2}
    \overline{\left|\mathcal{M}_t+\mathcal{M}_u\right|^2}.
\end{equation}

Considering $C_1=C_2=1/\Lambda^2$, we obtain

\begin{equation}
    \langle\sigma v\rangle_{\gamma Z}
    \simeq
    \frac{\cos^2\theta_W\sin^2\theta_W}{18\pi}
    \frac{m_{\chi_1}^6}{\Lambda^8}
    \frac{(1-x)^3}{(1+r^2-2x)^2}
    \left(5-18x+21x^2-8x^3+12x^4\right),
    \label{eq:gammaZ_finite}
\end{equation}

where $0\leq x<1$ corresponds to the kinematically allowed regime for the annihilation process at $v\rightarrow0$. In the limit $x\rightarrow0$, we recover the expression given in Eq.~\eqref{ec4.4new}.

To quantify the corrections associated with the finite mass of the $Z$ boson, we define the ratio

\begin{equation}
    R_Z(x,r)=
    \frac{
        \left.\langle\sigma v\rangle_{\gamma Z}\right|_{m_Z\neq0}
    }{
        \left.\langle\sigma v\rangle_{\gamma Z}\right|_{m_Z=0}
    }.
    \label{eq:RZ_definition}
\end{equation}

Using Eqs.~\eqref{eq:gammaZ_finite} and \eqref{ec4.4new},
we obtain
\begin{equation}
    R_Z(x,r)=
    (1-x)^3
    \left(\frac{1+r^2}{1+r^2-2x}\right)^2
    \frac{5-18x+21x^2-8x^3+12x^4}{5}.
    \label{eq:RZ}
\end{equation}

As expected, $R_Z\rightarrow1$ in the limit $x\rightarrow0$, while the annihilation rate vanishes as $x\rightarrow1$.

For unresolved lines, the combined contribution of the $\gamma\gamma$ and $\gamma Z$ annihilation channels, normalized to two photons as in Eq.~\eqref{Eqsv}, can be written as

\begin{equation}
    \langle\sigma v\rangle_{\rm line}^{m_Z\neq0}
    =
    \langle\sigma v\rangle_{\gamma\gamma}
    \left(1+R_Z\tan^2\theta_W\right).
    \label{eq:line_finite}
\end{equation}

Since $\langle\sigma v\rangle_{\rm line}\propto\Lambda^{-8}$, the ratio between the lower bounds on $\Lambda$ obtained with and without finite-$m_Z$ corrections, for the same experimental upper limit, is given by

\begin{equation}
    \frac{\Lambda_{\min}^{m_Z\neq0}}
    {\Lambda_{\min}^{m_Z=0}}
    =
    \left(\cos^2\theta_W+R_Z\sin^2\theta_W\right)^{1/8}.
    \label{eq:Lambda_correction}
\end{equation}

The percentage corrections to the DM annihilation cross section into $\gamma Z$ lines and to the inferred lower bounds on $\Lambda$ are defined, respectively, as

\begin{equation*}
    \delta_{\gamma Z}
    \equiv 100\left(1-R_Z\right),
    \label{eq:delta_gammaZ}
\end{equation*}

and

\begin{equation*}
    \delta_{\Lambda}
    \equiv 100\left(
    1-\frac{\Lambda_{\min}^{m_Z\neq0}}
    {\Lambda_{\min}^{m_Z=0}}
    \right).
    \label{eq:delta_Lambda}
\end{equation*}

In Table~\ref{tab:finite_mZ}, we summarize these corrections for different DM masses and the two mass ratios considered in this work, adopting $m_Z=91.1876$~GeV and $\sin^2\theta_W=0.231$.

\vspace{0.2cm}

\begin{table}[ht!]
    \centering
    \begin{tabular}{|c|c|c|c|c|}
        \hline
        \multirow{2}{*}{$m_{\chi_1}$ [GeV]}
        & \multicolumn{2}{c|}{$r=1.1$}
        & \multicolumn{2}{c|}{$r=2$} \\
        \cline{2-5}
        & $\delta_{\gamma Z}$ [\%]
        & $\delta_{\Lambda}$ [\%]
        & $\delta_{\gamma Z}$ [\%]
        & $\delta_{\Lambda}$ [\%] \\
        \hline
        150  & 37.49 & 1.126 & 43.40 & 1.312 \\
        \hline
        200  & 22.69 & 0.671 & 26.77 & 0.795 \\
        \hline
        300  & 10.62 & 0.310 & 12.71 & 0.372 \\
        \hline
        1000 & 0.99  & 0.029 & 1.20  & 0.035 \\
        \hline
        2000 & 0.25  & 0.007 & 0.30  & 0.009 \\
        \hline
    \end{tabular}
    \caption{Percentage corrections to $\langle\sigma v\rangle_{\gamma Z}$
    and to the lower bounds on $\Lambda$ associated with the
    finite mass of the $Z$ boson, for different DM masses and
    mass ratios $r=m_{\chi_2}/m_{\chi_1}$.}
    \label{tab:finite_mZ}
\end{table}

\bibliographystyle{JHEPfixed}
\bibliography{references}


\end{document}